\documentclass[a4paper,11pt]{article}
\pdfoutput=1 

\usepackage{jcappub} 
\usepackage{appendix}

\usepackage[T1]{fontenc} 
\usepackage{graphicx}
\usepackage{epsfig}
\usepackage{rotate}
\usepackage{amsmath}
\usepackage{amssymb}
\usepackage{amsfonts}
\usepackage{bm}
\usepackage{tablefootnote}
\usepackage{enumerate}
\usepackage{afterpage}
\usepackage{xcolor}
\usepackage{natbib, hyperref}

\UseRawInputEncoding

\def\be{\begin{equation}}
\def\ee{\end{equation}}
\def\bea{\begin{eqnarray}}
\def\eea{\end{eqnarray}}

\title{Testing Coupled Quintessence with Galaxy-HI Cross Power}

\author{Mponeng Kopana$^{1}$, Catherine Cress$^{1}$, James Chibueze$^{1}$}

\affiliation{$^{1}$UNISA Centre for Astrophysics and Space Sciences (UCASS), 
College of Science, Engineering and Technology, University of South Africa,\\ 
Cnr Christian de Wet Rd and Pioneer Avenue, Florida 1709, P.O. Box 392, 0003 UNISA, South Africa\\}

\abstract{
We forecast the sensitivity of galaxy-HI intensity mapping cross power spectrum multipoles to a cold dark matter coupled quintessence model. In this model a late acting fifth force changes the growth of structure, while the relativistic dipole probes the odd parity contribution to the cross correlation. We combine DESI-like spectroscopic galaxy samples with SKAO-like HI surveys, incorporating beam smoothing, foreground removal, instrumental noise and galaxy shot noise in the signal and covariance as appropriate. For the fiducial DESI BGS $\times$ SKAO Band~2 configuration, the even multipoles provide substantially greater sensitivity to the differences between the coupled-quintessence and GR predictions than the relativistic dipole. The latter remains weak for the tracer and survey assumptions considered here; changing the fifth-force range or extending the redshift coverage does not by itself produce a strong dipole detection.
}

\begin{document}
\maketitle
\date{\today}
\flushbottom

\section{Introduction}

The discovery of late-time cosmic acceleration \citep{SupernovaSearchTeam:1998fmf,SupernovaCosmologyProject:1998vns} raised the question of whether acceleration reflects a dark-energy component, such as a cosmological constant or dynamical quintessence, or a departure from General Relativity (GR) \citep{Bonvin:2023jjq,Wang:2023tjj}. While GR describes gravity through the curvature of spacetime, modified-gravity (MG) theories explore alternative descriptions in which additional degrees of freedom, often in the form of scalar fields, can introduce new gravitational interactions beyond those predicted by GR \citep{Pogosian:2007sw,Hu:2007nk,Horndeski:2024hee,Bonvin:2023jjq,Capozziello:2003tk,Carroll:2003wy,Dvali:2000rv,Koyama:2005kd,Gubitosi:2012hu,Horndeski:1974wa,BenAchour:2016cay}. Such scalar fields can mediate a fifth force and alter the growth of cosmic structure, although their effects may be screened in particular environments.\citep{Khoury:2003aq,Hinterbichler:2010es,Khoury:2013yya,Bonvin:2023jjq,Joyce:2014kja}.

Local tests, including Solar System measurements, tightly constrain additional forces \citep{Will:2014kxa,Burrage:2017qrf,Hinterbichler:2010es,Merkowitz:2010kka}. To satisfy these local constraints while allowing potentially observable cosmological effects, screening mechanisms can suppress scalar-mediated forces in dense environments while allowing them to remain relevant on cosmological scales \citep{Wang:2012kj,Hinterbichler:2010es,observations:2022mik,Brax:2021wcv}. Different screening mechanisms achieve this suppression through distinct physical processes. In the chameleon scenario, the effective scalar mass increases in dense regions, thereby suppressing the scalar-mediated force \citep{Khoury:2003aq,Hinterbichler:2010es,DeLeo:2026luv,Zaregonbadi:2025ils,Chakrabarti:2022zvv}. The Vainshtein mechanism instead relies on nonlinear derivative interactions that become important near massive objects, effectively screening the scalar force \citep{Capozziello:2013ava,Vainshtein:1972sx,Hinterbichler:2010es,Brando:2023fzu,Lazanu:2024mzj}. In the symmetron scenario, the symmetry is restored at high densities, suppressing the coupling between matter and the scalar field \citep{Hinterbichler:2010es,Castello:2024jmq,Wang:2023tjj}. Other mechanisms are like kinetic (K-mouflage) screening, which suppresses the fifth force through nonlinear kinetic interactions when scalar-field gradients become large \citep{Brax:2013fda,Brax:2012gr}, Dilaton screening, which weakens the coupling between the scalar field and matter in dense environments, and environmentally dependent Dilaton screening, in which the scalar field approaches a least-coupling value, suppressing its interaction with matter \citep{Wang:2023tjj,Damour:1994zq}.

Motivated by the work of \citep{Castello:2024jmq}, investigated whether modified gravity and dark-sector interactions could be distinguished observationally, we focus on the coupled quintessence (CQ) scenario in this work. Their study highlighted an important degeneracy, modifications to the gravitational interaction and an additional fifth force acting on CDM can produce similar signatures in standard cosmological probes, making it challenging to identify the underlying physical mechanism. We adopt the same symmetron inspired screening mechanism to model the CQ scenario, in which the scalar field couples directly only to CDM, while baryons remain uncoupled \citep{Bonvin:2023jjq,Mirpoorian:2023utj,Castello:2024jmq,Wang:2023tjj,Hui:2009kc,Amendola:2016saw,Asghari:2019qld}. We therefore investigate whether the effects of this additional interaction can be distinguished from GR through the galaxy--HI cross-power spectrum and its multipoles. The multitracer technique offers a way to mitigate limitation by combining different tracers of the same underlying matter distribution, whose distinct clustering biases provide additional information beyond that available from a single tracer \citep{Seljak:2008xr,2009JCAP...08..020M}. Recent work by \citep{Montano:2024xrr} has demonstrated the potential of this approach to improve the detection of relativistic effects in a DESI-like Bright Galaxy Survey, particularly at low redshifts. Motivated by these findings, we investigate whether combining galaxies with HI intensity mapping through their cross-power spectrum can provide additional sensitivity to the differences between CQ and GR.

A central aspect of this investigation is to assess how sensitively gravitational redshift can be measured through the cross-correlation of these tracers.
Gravitational redshift probes the gravitational potential and provides information complementary to measurements of structure growth \citep{Hui:2009kc,Castello:2024lhl,Bonvin:2023jjq}. Together with Doppler and selection effects \citep{Maartens:2021dqy}, it contributes to the odd-parity dipole of the cross-correlation between distinct tracers. However, the dipole is considerably smaller than the standard even multipoles, making it challenging to detect with current and forthcoming surveys \citep{Bonvin:2015kuc,Jolicoeur:2024oij,Addis:2025rre,Gaztanaga:2015jrs}. Its amplitude depends on the contrasting properties of the two tracer populations, particularly their difference in clustering bias. Although the unit bias difference, provides a useful fiducial assumption, it does not necessarily guarantee a detectable signal. This motivates us to investigate whether combining DESI BGS and ELG galaxies \citep{Jelic-Cizmek:2020pkh,Gonzalez:2026gjd,DESI:2016fyo,Yahia_Cherif_2021,Jelic-Cizmek:2020pkh,Berti:2023viz,Dlamini:2023afk} with SKAO Band 1 and band 2 HI intensity mapping \citep{Jolicoeur:2023tcu,Dlamini:2023afk,Spinelli:2021emp,Santos:2015gra} can provide sufficient sensitivity to the gravitational-redshift contribution and, ultimately, in future help distinguish the modified gravity and dark-sector interactions \citep{Castello:2024jmq} . We begin with the CQ model and its growth prediction, then construct the two tracer observable and its observational response, and finally compare the multipole SNRs with GR.

The following sections are as follows.  Section  \ref{CQMOdel}  presents the theoretical framework of coupled quintessence, highlighting how the interaction between dark matter and a scalar field modifies the growth of cosmic structures and the gravitational interaction relative to General Relativity. Section \ref{Observed Tracer Fluctuations} introduces the observed power spectrum and their corresponding general relativistic kernels. Section \ref{suveryC} specifies the survey configurations and tracer properties adopted in our forecasts. Section \ref{mutipoles} we investigate the even and odd multipoles of the galaxy--HI cross-power spectrum to probe relativistic effects and examines the impact of beam and foreground window functions in modified gravity. Section \ref{discussion} presents and discusses the forecast results, including comparisons across survey configurations and multipole contributions. Finally, Section \ref{conclusion} summarizes our main findings and conclusions. The Appendix \ref{Append} presents the perturbative solution for the modified growth factor.

\section{The Coupled Quintessence Framework} \label{CQMOdel}

We describe the scalar perturbation using the quasi-static approximation, in which spatial gradients dominate time derivatives on sub-horizon scales when the field tracks the minimum of a slowly evolving effective potential \citep{Mirpoorian:2023utj}. In this limit, the scalar-field perturbation is sourced by the CDM density contrast $\delta_c$ \citep{Wang:2023tjj}:
\begin{equation} \delta\phi(z, k) = -\frac{\beta(z)\rho_c\delta_c}{k^2(1+z)^2+m^2(z)}, \label{eq:delta_phi_QSA_CQ} \end{equation}
Here $m(z)$ is the effective scalar mass, which sets the fifth-force range, and $\beta(z)$ is the CDM--scalar coupling. In CQ, the Einstein equations are not intrinsically modified \citep{Bonvin:2023jjq}; instead, the extra force enters the CDM Euler equation, while baryons respond to the usual gravitational potential \citep{Amendola:1999er,Baldi:2008ay,Amendola:2016saw}. This produces the following effective enhancement in the growth equation \citep{Bonvin:2022tii,Castello:2024jmq}:
\begin{equation} \ddot{\delta}+\mathcal{H}\dot{\delta} = 4\pi G a^2\rho\delta \left[ 1+ \frac{2\beta^{2}(z)k^2(1+z)^2}{m^2(z)+k^2(1+z)^2} \left(\frac{\rho_c}{\rho}\right)^2 \left(\frac{\delta_c}{\delta}\right) \right], \end{equation}
We express this enhancement as the ratio of an effective growth coupling to Newton's constant:
\begin{equation} \mathcal{G}_{\rm CQ}(z,k) =\frac{G_{\rm eff}^{\rm CQ}(z,k)}{ G} = \left[ 1+ \frac{2\beta^{2}(z)k^2(1+z)^2}{m^2(z)+k^2(1+z)^2} \left(\frac{\rho_c}{\rho}\right)^2 \left(\frac{\delta_c}{\delta}\right) \right]. \label{eq:Geff_G_z} \end{equation}

The factor $(\rho_c/\rho)^2(\delta_c/\delta)$ reflects the fact that only CDM experiences the fifth force. When the CDM and total-matter density contrasts are approximated as equal, the density-ratio part becomes $(\Omega_{c0}/\Omega_{m0})^2$, with $\Omega_{c0}$ and $\Omega_{m0}$ the present-day CDM and total-matter density parameters.

We define the linear growth factor $D(z,k)$ by
\begin{equation} \delta_{m}(z, k) = D(z, k) \delta_{m0}(k)\,, \label{eq:matter_densitycontrast_D} \end{equation}
where $\delta_{m0}$ is the present-day matter density contrast. The corresponding logarithmic growth rate is

\begin{equation}
f(z,k)
=
-\frac{d\ln D(z,k)}{d\ln (z + 1)},
\label{eq:frowrate_MG}
\end{equation}
For the GR reference model we use the approximation
\begin{equation}
    f_{\rm{GR}}(z) =\Omega_{m}(z)^{\gamma}\;,
    \label{eq:growthr_GR}
\end{equation}
with growth index $\gamma=0.55$ \citep{Hudson_2012,Bull:2015lja}. To quantify departures from this reference, we write

\begin{equation}
D(z,k)
=
D_{\rm GR}(z)
\left[1+\epsilon(z,k)\right],
\label{eq:DMG_eps}
\end{equation}
where $\epsilon(z,k)$ is the fractional growth modification associated with \eqref{eq:Geff_G_z}; its perturbative treatment is described in Appendix~\ref{Append}. In the GR limit, $\mathcal{G}=1$ and $\epsilon=0$. Integrating \eqref{eq:growthr_GR} with $D_{\rm GR}(0)=1$ gives
\begin{equation}
    D(z,k)=D_{\rm GR}(z) \quad \longrightarrow \quad D_{\rm GR}(z)
=
\exp\left\{
-\int_{0}^{z}
\frac{dz'}{1+z'}
\left[\Omega_m(z')\right]^{\gamma}
\right\}.
\label{eq:DGR}
\end{equation}

To suppress early-time departures from GR, we adopt a late-time activation prescription \citep{Hinterbichler:2010es,Brax:2012gr,Hojjati:2015ojt,Wang:2023tjj,Morales-Navarrete:2025lzp}. Our baseline transition is $z_{*}=1$: the fifth force is absent for $z\geq z_{*}$ and active below it. We parameterize the coupling by
\begin{equation}
    \beta(z)
    =
    \beta^{*}
    \sqrt{
        \Theta(z_{*}-z)
        \left[
            1-
            \left(
                \frac{1+z}{1+z_{*}}
            \right)^3
        \right]
    }\,.
    \label{eq:beta_CQ_z}
\end{equation}
The parameter $\beta^{*}$ sets the coupling amplitude; it is not the coupling evaluated at $z_{*}$, where $\beta(z_{*})=0$. We apply the same activation prescription to the scalar mass:
\begin{equation}
    m(z)
    =
    \frac{1}{\lambda_C}
    \sqrt{
        \Theta(z_{*}-z)
        \left[
            1-
            \left(
                \frac{1+z}{1+z_{*}}
            \right)^3
        \right]
    }.
    \label{eq:m_CQ_z}
\end{equation}
Here $\lambda_C$ is the characteristic Compton wavelength setting the fifth-force range. The step function is
\begin{equation}
    \Theta(z_{*}-z)
    =
    \begin{cases}
        1, & z<z_{*}\quad \mathrm{(CQ)},\\[2mm]
        0, & z\geq z_{*}\quad \mathrm{(GR)}.
    \end{cases}
    \label{eq:step_function_CQ}
\end{equation}

The scale dependence of $\mathcal{G}_{\rm CQ}(z,k)$ is controlled by the Compton wavelength
$\lambda_C$, with the fifth-force contribution becoming important when the Fourier mode satisfies \citep{Samanta:2026pvb}
\[
    k(1+z) \gtrsim m(z).
\]

\begin{figure}[! h]
\centering 
\includegraphics[width=15.6cm, height=10cm]{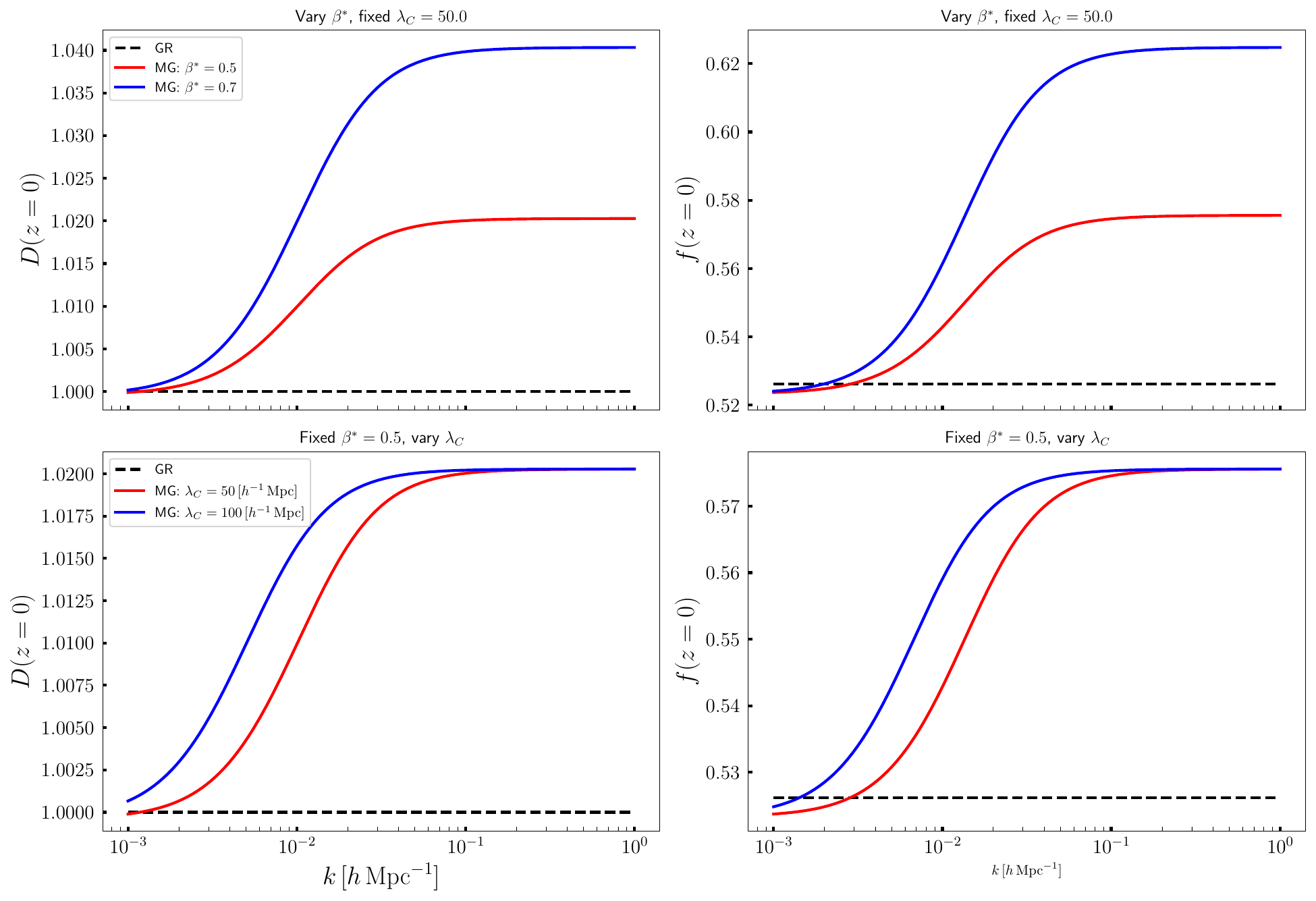}
\caption{Growth-rate and growth-factor predictions for the coupled-quintessence model.}
\label{fig:DESI_relativistic_effects}
\end{figure}



\section{Observed Number Counts and Power Spectra}  \label{Observed Tracer Fluctuations}

We now connect the CQ growth prediction to an observable two-tracer power spectrum. At sky direction $\hat{\mathbf n}$ and redshift $z$, the observed galaxy number-count contrast is
\begin{equation}
\Delta(\hat{\mathbf n}, z)\equiv \frac{N(\hat{\mathbf n},z)-\bar N(z)}{\bar N(z)},
\end{equation}
Here $N(\hat{\mathbf n},z)$ is the number of galaxies in a pixel and $\bar N(z)$ its mean at that redshift \citep{Castello:2024jmq}. We also use the shorthand

\begin{equation}
\Delta_g=\frac{N_g-\bar N_g}{\bar N_g},
\label{eq:galaxy_number_count}
\end{equation}

with the position and redshift arguments suppressed. The observed contrast differs from the rest-frame source-density contrast, $\delta_g=(n_g-\bar n_g)/\bar n_g$, because volume, redshift and luminosity perturbations alter the observed counts \citep{Beutler:2020evf,Alonso:2015uua}. At linear order, the local terms retained here separate into Newtonian and relativistic contributions:

\begin{align}
\Delta_{\rm obs}
&=
\Delta_{\rm N}
+\Delta_{\rm R}
\nonumber\\
&=
\bigg{[}\delta
-\frac{1}{\mathcal{H}}
{\boldsymbol n}\!\cdot\!\nabla
({\boldsymbol v}\!\cdot\!{\boldsymbol n})
\bigg{]}
+\bigg{[
\frac{1}{\mathcal{H}}
{\boldsymbol n}\!\cdot\!\nabla\Psi
+\frac{1}{\mathcal{H}}
(\dot{\boldsymbol v}\!\cdot\!{\boldsymbol n})
+\mathcal{A}
({\boldsymbol v}\!\cdot\!{\boldsymbol n})
\bigg]},
\label{eq:delta_obs}
\end{align}
Here $\boldsymbol{v}$ is the peculiar velocity, $\Psi$ the gravitational potential and $\boldsymbol n\cdot\nabla$ the line-of-sight derivative.

The Newtonian contribution consists of the density and Kaiser redshift-space distortion (RSD) terms, while the relativistic contribution contains the local gravitational potential and Doppler corrections. We neglect the integrated relativistic terms, such as weak lensing convergence and the integrated Sachs--Wolfe effect, since they are subdominant for the modified gravity model considered here and do not provide independent constraints beyond those from the growth of structure \citep{Bonvin:2023jjq,Castello:2024jmq,Castello:2024lhl}.

Expressing perturbations in terms of the matter density contrast $\delta_m$ \citep{Jolicoeur:2017nyt}, the observed number-count contrast becomes

\begin{align}
\Delta(z,\mathbf{k})
&=
\underbrace{\Big[b
+f\mu^2\Big]\delta_m(z,\mathbf{k})}_{\rm Newtonian}
+\underbrace{
\frac{\mathcal{H}^2}{k^2}\alpha\,\delta_m(z,\mathbf{k})
+i\mu \frac{\mathcal{H}}{k}\mathcal{A}\,
\delta_m(z,\mathbf{k})\;,
}_{\rm Relativistic}
\nonumber\\
&=
\mathcal{K}(z,k,\mu)\,
\delta_m(z,\mathbf{k}),
\label{eq:full_density_contrast}
\end{align}

Here $\delta_m$ obeys \eqref{eq:matter_densitycontrast_D}, $\mu=\hat{\mathbf{k}}\cdot\hat{\mathbf{n}}$, and $\mathcal K$ collects the density, redshift-space and local relativistic terms. The same kernel form applies to GR and CQ, with growth rate
\begin{equation}
f=
\begin{cases}
f_{\rm GR}(z), & \text{GR},\\[2mm]
f(z,k), & \text{MG}.
\end{cases}
\label{eq:f_GR_MG}
\end{equation}

The potential and Doppler coefficients depend on that growth rate:
\begin{align}
\alpha
&=
f\left[3-b_e(z)\right]
+
\frac{3}{2}\Omega_m(z)
\bigg[
2+b_e(z)-f
-4\mathcal{Q}(z)
-\frac{2[1-\mathcal{Q}(z)]}
{\chi(z)\mathcal{H}(z)}
-\frac{\dot{\mathcal{H}}(z)}
{\mathcal{H}(z)^2}
\bigg]\;,\nonumber\\
\mathcal{A}
&= f
\bigg[b_e(z)-2\mathcal{Q}(z)
+\frac{2[\mathcal{Q}(z)-1]}
{\chi(z)\mathcal{H}(z)}
-\frac{\dot{\mathcal{H}}(z)}
{\mathcal{H}(z)^2}\bigg]\;.
\label{eq:coeff_Doppler_unified__alpha}
\end{align}
Consequently, for GR,
\begin{equation}
f=f_{\rm GR}(z),
\qquad
\alpha=\alpha(z), \qquad \mathcal{A} = \mathcal{A}(z)\;,
\end{equation}
whereas for CQ,
\begin{equation}
f=f(z,k),
\qquad
\alpha=\alpha(z,k), \qquad \mathcal{A} = \mathcal{A}(z,k)\;,
\end{equation}
A dot denotes differentiation with respect to conformal time, and $\chi$ is the comoving radial distance. The clustering bias $b$, evolution bias $b_e$ and magnification bias $\mathcal Q$ specify the response of each tracer and its selection function; we give their prescriptions below.

We obtain the tracer auto- and cross-power spectra from the Fourier-space two-point function:
\begin{equation}
\langle \Delta_X(\boldsymbol{k},\mu,z)\, \Delta_Y(\boldsymbol{k}',\mu,z) \rangle
= (2\pi)^3 \, \delta_D(\boldsymbol{k}+\boldsymbol{k}') \, P_{XY}(k,\mu,z)\;.
\label{eq:Power_with_Dirac_delta}
\end{equation}
The three-dimensional Dirac delta $\delta_D$ imposes translation invariance \citep{Dodelson:2003ft}. From \eqref{eq:matter_densitycontrast_D} and \eqref{eq:full_density_contrast}, we have

\begin{equation}
P_{XY} = D(z,k)\mathcal{K}_X(z, k,\mu)
\mathcal{K}_Y^{*}(z,k,\mu)
P_{m,0}(k);,
\label{eq:tracer_power_spectrum}
\end{equation}

Here $P_{XY}$ is an auto-spectrum for $X=Y$ and a cross-spectrum otherwise.  Where $X,Y\in{g,\mathrm{HI}}$ denote the two tracers, and $P_{m,0}(k)$ is the matter power spectrum at $z =0$ (computed with CLASS \cite{Blas:2011rf}). 

\section{Relativistic Galaxy Clustering} \label{suveryC}

We specify the tracer properties for DESI-like spectroscopic galaxy surveys and SKAO-like HI intensity mapping (IM) surveys \citep{DESI:2016fyo,Yahia_Cherif_2021,SKA:2018ckk,Jolicoeur:2023tcu}. These properties are important for modelling the observed tracer fluctuations and their associated relativistic corrections. In particular, the evolution and magnification biases, $b_e(z)$ and $\mathcal Q(z)$, describe the redshift evolution and flux-selection effects of the tracer populations, respectively \citep{Alonso:2015uua}. Their accurate modelling is therefore essential when investigating the scale- and redshift-dependent signatures of the CQ model.

For a spectroscopic galaxy sample, the evolution and magnification biases are determined by the redshift and luminosity dependence of the observed comoving number density. Let $n(z;L>L_c)$ denote the comoving number density of galaxies brighter than the luminosity threshold $L_c$. The magnification and evolution biases are then defined as logarithmic derivatives of the cumulative number counts \citep{Maartens:2021dqy,Bertacca:2014hwa},
\begin{equation}
\mathcal{Q}_{\rm g}
=
-\frac{\partial\ln n(z;L>L_c)}
{\partial\ln L_c},
\qquad
b_{e,\rm g}
=
-\frac{\partial\ln n(z;L>L_c)}
{\partial\ln(1+z)}.
\label{eq:general_mag_and_evo_bias}
\end{equation}
We consider two DESI-like spectroscopic galaxy samples: the Bright Galaxy Survey (BGS), covering $0<z<0.5$, and the Emission Line Galaxy (ELG) sample, covering $0.6<z<1.6$, as summarised in Table~\ref{tab:skao-band2_specs}. Following the prescriptions of \cite{Jelic-Cizmek:2020pkh}, we model their linear galaxy biases as
\begin{equation}
b_{\rm g}^{\rm BGS}(z,k)
=
\frac{1.34}{D(z,k)},
\qquad
b_{\rm g}^{\rm ELG}(z,k)
=
\frac{0.84}{D(z,k)},
\label{eq:desi_galaxy_bias}
\end{equation}
where $D(z,k)$ is the linear growth factor, taking the scale-dependent form $D_{\rm MG}(z,k)$ in modified gravity and the scale-independent form $D_{\rm GR}(z)$ in General Relativity (GR).

For the DESI BGS sample, we adopt the redshift-dependent magnification and evolution bias fitting functions of \cite{Maartens:2021dqy},
\begin{equation}
\begin{aligned}
\mathcal{Q}_{\rm g}(z)
&=0.282+2.36z+2.27z^2+11.1z^3,\\
b_{e,\rm g}(z)
&=-2.25-4.02z+0.318z^2-14.6z^3.
\end{aligned}
\label{eq:desi_bgs_biases_fits}
\end{equation}
For the DESI ELG sample, we adopt the redshift-dependent magnification bias values listed in Table~\ref{tab:Q_elg}, following \citep{Jelic-Cizmek:2020pkh}. The evolution bias is calculated from the redshift evolution of the comoving galaxy number density. Using the standard definition \citep{Maartens:2021dqy,Friedman-Shaw:2024fgq}, we write
\begin{equation}
b_{e,\rm g}(z)
=
109.76z^3-378.89z^2+448.14z-181.53\;.
\end{equation}

\begin{table}[htbp]
    \centering
    \caption{Redshift-dependent magnification bias adopted for the DESI ELG tracer \citep{Jelic-Cizmek:2020pkh}.}
    \label{tab:Q_elg}
\begin{tabular}{cc|cc}
\hline
$z$ & $\mathcal{Q}(z)$ & $z$ & $\mathcal{Q}(z)$ \\
\hline
0.60 & 1.125 & 1.15 & 0.975 \\
0.65 & 1.150 & 1.20 & 0.875 \\
0.70 & 1.175 & 1.25 & 0.800 \\
0.75 & 1.200 & 1.30 & 0.675 \\
0.80 & 1.250 & 1.35 & 0.575 \\
0.85 & 1.400 & 1.40 & 0.575 \\
0.90 & 1.500 & 1.45 & 0.000 \\
0.95 & 1.400 & 1.50 & 0.000 \\
1.00 & 1.250 & 1.55 & 0.000 \\
1.05 & 1.175 & 1.60 & 0.000 \\
1.10 & 1.075 &      &       \\
\hline
\end{tabular}
\end{table}

Unlike spectroscopic galaxy surveys, HI intensity mapping measures the integrated 21-cm emission from unresolved galaxies, producing a continuous brightness-temperature field. Consequently, the selection terms for HI intensity mapping differ from those of galaxy number counts. For the HI tracer, we adopt the critical magnification bias $\mathcal{Q}_{\rm H}=1.0$ \citep{Alonso:2015uua,Maartens:2021dqy,Jolicoeur:2020eup}. The evolution bias is determined by the redshift evolution of the mean HI brightness temperature, $\bar{T}_{\rm H}(z)$. Following \citep{Alonso:2015uua,Maartens:2021dqy,Bonvin:2013ogt,Hall:2012wd}, we write
\begin{equation}
b_{e,\rm H}(z)
=
-\frac{{\rm d}\ln[(1+z)^{-1}
\mathcal{H}\bar{T}_{\rm HI}]}
{{\rm d}\ln(1+z)}.
\label{eq:evolution_bias_HI}
\end{equation}
We consider the SKA-Mid telescope operating in single-dish mode \citep{Jolicoeur:2023tcu}, adopting Band~1 over the redshift range $0.35<z<3.05$ and Band~2 over $0.10<z<0.58$, as summarised in Table~\ref{tab:skao-band2_specs}. The mean HI brightness temperature is modelled using the fitting function adopted in \citep{Jolicoeur:2020eup,Villaescusa-Navarro:2018vsg,Santos:2017qgq,Alonso:2015uua,2012arXiv1209.1041B},
\begin{equation}
\bar{T}_{\rm H}(z)
=
0.0559+0.2324z-0.0241z^2
\quad {\rm mK}.
\label{eq:background_brightness_temperature}
\end{equation}
For the HI clustering bias, we adopt the fitting function calibrated using numerical simulations \citep{Kopana:2024ndr,Jolicoeur:2023tcu,Villaescusa-Navarro:2018vsg,2021IJMic...1..428P},
\begin{equation}
b_{\rm H}(z)
=
0.842+0.693z-0.0460z^2.
\label{eq:bias_HI}
\end{equation}
The specifications of the individual surveys and the overlapping DESI--SKAO configurations considered in this work are summarised in Table~\ref{tab:skao-band2_specs}.

\begin{table}[ht]
\centering
\caption{Clustering survey specifications.}
\label{tab:skao-band2_specs}
\begin{tabular}{lcc}
\hline
Survey & Parameter & Value \\
\hline
SKAO HI IM Band 1/2 (H)
& Redshift range, $z$
& $0.35 - 3.05\/$ \\
& 
& $/\;0.10 - 0.58$ \\
& Dish diameter, $D_{\rm d}$
& $15~{\rm m}$ \\
& Total observing time, $t_{\rm tot}$
& $10\;[10^{3}~{\rm hr}]$ \\
& Sky area coverage, $\Omega_{\rm sky}$
& $20\;[10^{3}~{\rm deg}^{2}]$ \\
& Dish receiver temperature, $T_{\rm d}$
& $25~{\rm K}$ \\
\hline
DESI BGS/ELG (g)
& Redshift range, $z$
& $0.0 - 0.507$ \\
& 
& $/\;0.6 - 1.$ \\
& Sky area coverage, $\Omega_{\rm sky}$
& $15\;[10^{3}~{\rm deg}^{2}]$ \\
\hline
DESI BGS $\times$ SKAO HI IM Band 2 (gH)
& Redshift range, $z$
& $0.1 - 0.50$ \\
& Total observing time, $t_{\rm tot}$
& $7\;[10^{3}~{\rm hr}]$ \\
& Sky area coverage, $\Omega_{\rm sky}$
& $10\;[10^{3}~{\rm deg}^{2}]$ \\
\hline
DESI ELG $\times$ SKAO HI IM Band 1 (gH)
& Redshift range, $z$
& $0.6 - 1.6$ \\
& Total observing time, $t_{\rm tot}$
& $7\;[10^{3}~{\rm hr}]$ \\
& Sky area coverage, $\Omega_{\rm sky}$
& $10\;[10^{3}~{\rm deg}^{2}]$ \\
\hline
\end{tabular}
\end{table}

\section{Multipole Expansion of the Power Spectrum} \label{mutipoles}

The cross-power spectrum between spectroscopic galaxies ($X=g$) and HI intensity mapping ($Y=H$) can contain both even and odd multipoles, including the relativistic dipole \citep{Castello:2024jmq}. Although galaxy shot noise and HI thermal noise do not contribute directly to the mean cross-spectrum, they enter its covariance through the corresponding auto-spectra \citep{2009JCAP...08..020M,Berti:2023viz,Cunnington:2021czb,Villaescusa-Navarro:2018vsg,Castorina:2017inr,Montano:2026qmu}. Following \citep{Sakr:2025xem,Jolicoeur:2023tcu,Berti:2023viz}, we assume a common survey area of $10\,000\,\mathrm{deg}^2$ for the overlapping galaxy and HI surveys, as summarised in Table~\ref{tab:skao-band2_specs}.

To characterise the angular dependence of the cross-power spectrum, we decompose it into multipole moments by projecting the anisotropic power spectrum onto the Legendre polynomial basis:
\begin{equation}
P^{(\ell)}_{\rm{gH}}(z,k)
=
\frac{2\ell+1}{2}
\int_{-1}^{1}
d\mu\,
\mathcal{L}_{\ell}(\mu)
P^{\rm{obs}}_{\rm{gH}}(z,k,\mu),
\label{eq:power_spectrum_multipoles}
\end{equation}
where $P_{\rm gH}$ is the galaxy--HI cross-spectrum defined in Eq.~\eqref{eq:Power_with_Dirac_delta}, $\ell$ denotes the multipole order, and $\mathcal{L}_{\ell}(\mu)$ is the Legendre polynomial of order $\ell$. 

The Legendre polynomials form an orthogonal basis over the interval $-1\leq\mu\leq1$, allowing the angular dependence of the cross-power spectrum to be separated into distinct multipole contributions. In this work, we consider the monopole ($\ell=0$), dipole ($\ell=1$), quadrupole ($\ell=2$), and hexadecapole ($\ell=4$), corresponding to
\begin{equation}
\begin{aligned}
\mathcal{L}_{0}(\mu) &= 1,\\
\mathcal{L}_{1}(\mu) &= \mu,\\
\mathcal{L}_{2}(\mu) &= \frac{1}{2}\left(3\mu^2-1\right),\\
\mathcal{L}_{4}(\mu) &= \frac{1}{8}
\left(35\mu^4-30\mu^2+3\right).
\end{aligned}
\label{eq:legendre_polynomials}
\end{equation}

The even multipoles are symmetric under the transformation $\mu\rightarrow-\mu$, whereas the odd multipoles are antisymmetric under this transformation \citep{Cunnington:2020mnn,Cunnington:2022ryj,Berti:2023viz,Chen:2024xfg,Montano:2024xrr}. For cross-correlations between distinct tracers, the odd multipoles arise from relativistic and other line-of-sight contributions, providing access to information that is absent from the standard even multipoles. In particular, the dipole contains contributions from relativistic effects, including gravitational redshift and Doppler terms, and is therefore of particular interest for testing deviations from GR \citep{Castello:2024jmq,Montano:2026qmu}.

We have astrophysical foreground contamination and the finite angular resolution of the telescope can modify the measured clustering signal and its dependence on the line-of-sight direction \citep{Spinelli:2021emp,Cunnington:2020wdu}. We account for both effects when modelling the observable SKAO Band~2 $\times$ DESI BGS cross-power spectrum.

One of the main challenges are for HI intensity mapping, the contamination from astrophysical foregrounds, which are generally much brighter than the cosmological HI signal and are vary smoothly along the line of sight. The foreground cleaning procedures preferentially remove Fourier modes with small line-of-sight wavenumbers, $k_\parallel$. Following \citep{Cunnington:2020mnn}, we exclude modes satisfying $|k_\parallel|<k_{\rm fg}$, where 
\begin{equation}
|k_\parallel| \geq k_{\rm fg}
\qquad \Longleftrightarrow \qquad
|\mu| \geq \mu_{\rm fg},
\qquad
\mu_{\rm fg}=\frac{k_{\rm fg}}{k}.
\end{equation}

we model this effect using a foreground cut-off of $k_{\rm fg}=0.005\,h\,\mathrm{Mpc}^{-1}$ \citep{Kopana:2023uew}.

For a Fourier mode with wavenumber $k$, the line-of-sight and transverse components are given by
\begin{equation}
k_\parallel=k\mu,
\qquad
k_\perp=k\sqrt{1-\mu^2},
\end{equation}

We therefore define the foreground window, 
\begin{equation}
    F_{\rm fg} =1-\exp\!\left[-\left(\frac{k_\parallel}{k_{\rm fg}}\right)^2\right]
\end{equation}
to be unity for modes that satisfy this condition and zero otherwise. For $k<k_{\rm fg}$, no angular modes survive the cut, and the foreground window consequently vanishes for all $\mu$.

The finite angular resolution of a single-dish HI intensity-mapping telescope introduces an additional observational effect by suppressing modes transverse to the line of sight \citep{Villaescusa-Navarro:2018vsg,Berti:2023viz,Cunnington:2022ryj}. We model this suppression using a Gaussian beam response,
\begin{equation}
B_{\rm beam}(k,\mu,z)
=\exp\left[
-\frac{(1-\mu^2)k^2\chi^2(z)\theta_{\rm beam}^2}
{16\ln 2}
\right],
\end{equation}
where $\chi(z)$ is the comoving distance and $\theta_{\rm beam}$ is the telescope beam full width at half maximum (FWHM). 

The beam responses therefore modifies the galaxy--HI cross-power spectrum according to \eqref{eq:power_spectrum_multipoles}
\begin{equation}
P_{Hg}^{\rm obs}(z,k,\mu)
=E_H(k,\mu,z)
P_{Hg}(z,k,\mu),
\end{equation}
with the foreground restriction imposed simultaneously. We combine the two observational effects into a single response function,
\begin{equation}
E_H(k,\mu,z)
=F_{\rm fg}(k,\mu,z)
B_{\rm beam}(k,\mu,z).
\end{equation}

\begin{figure}[!h]
\centering 
\includegraphics[width=\textwidth]{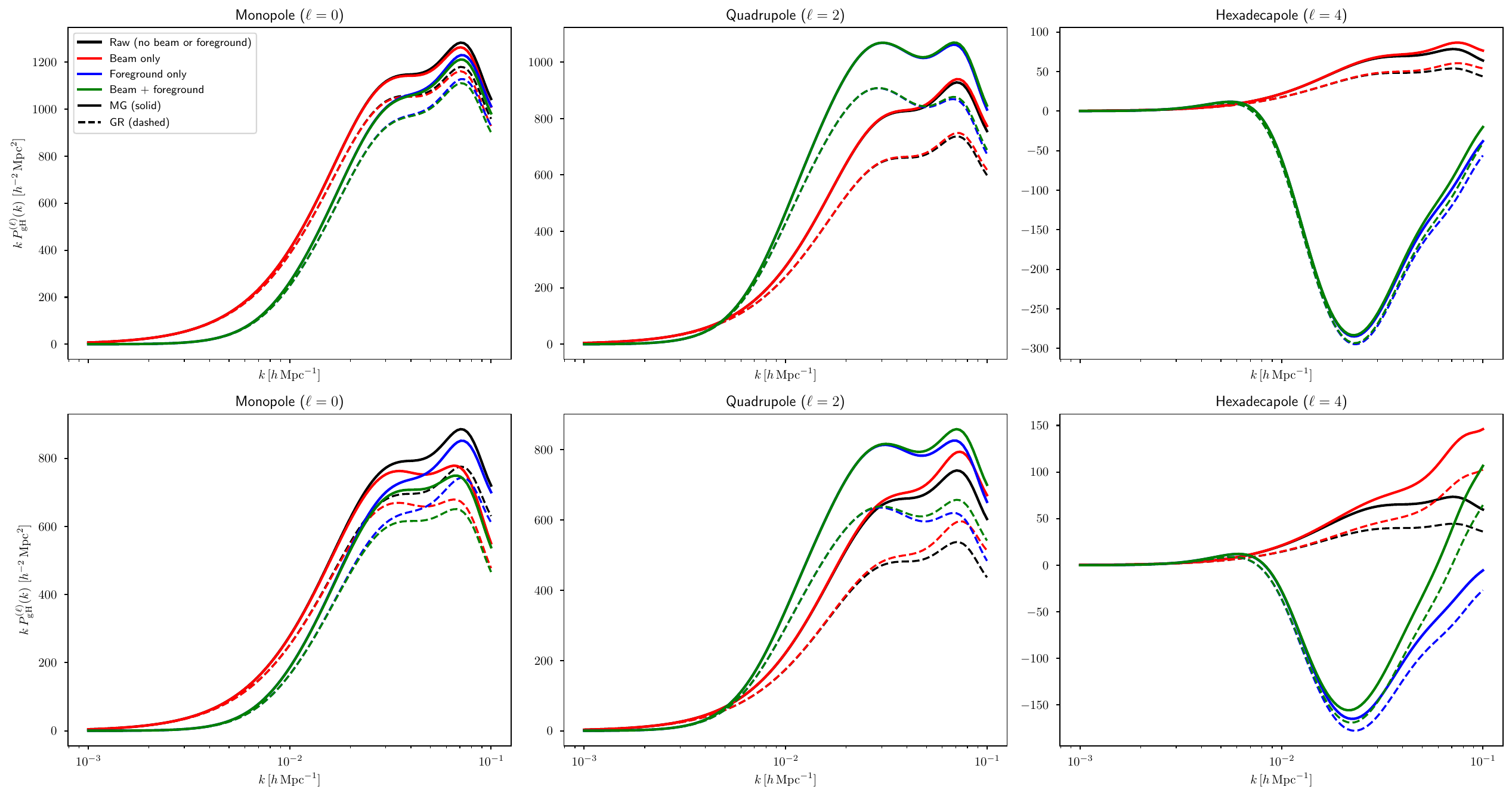}
\caption{Observed galaxy--HI cross-power spectrum even multipoles ($\ell=0,2,4$). The upper row shows DESI BGS $\times$ SKAO Band~2 at $z=0.4$, $z_\star=1$, while the lower row shows DESI ELG $\times$ SKAO Band~1 at $z=1.0$, $z_\star=2$. Both configurations use $\beta^\star=1$ and $\lambda_C=50\,h^{-1}\mathrm{Mpc}$. Solid curves represent coupled quintessence (MG), while dashed curves represent GR. Black, red, blue, and green curves denote the raw spectrum, beam only, foreground only, and beam plus foreground, respectively.}
\label{fig:observed_even_power}
\end{figure}

\begin{figure}[!h]
\centering 
\includegraphics[width=\textwidth]{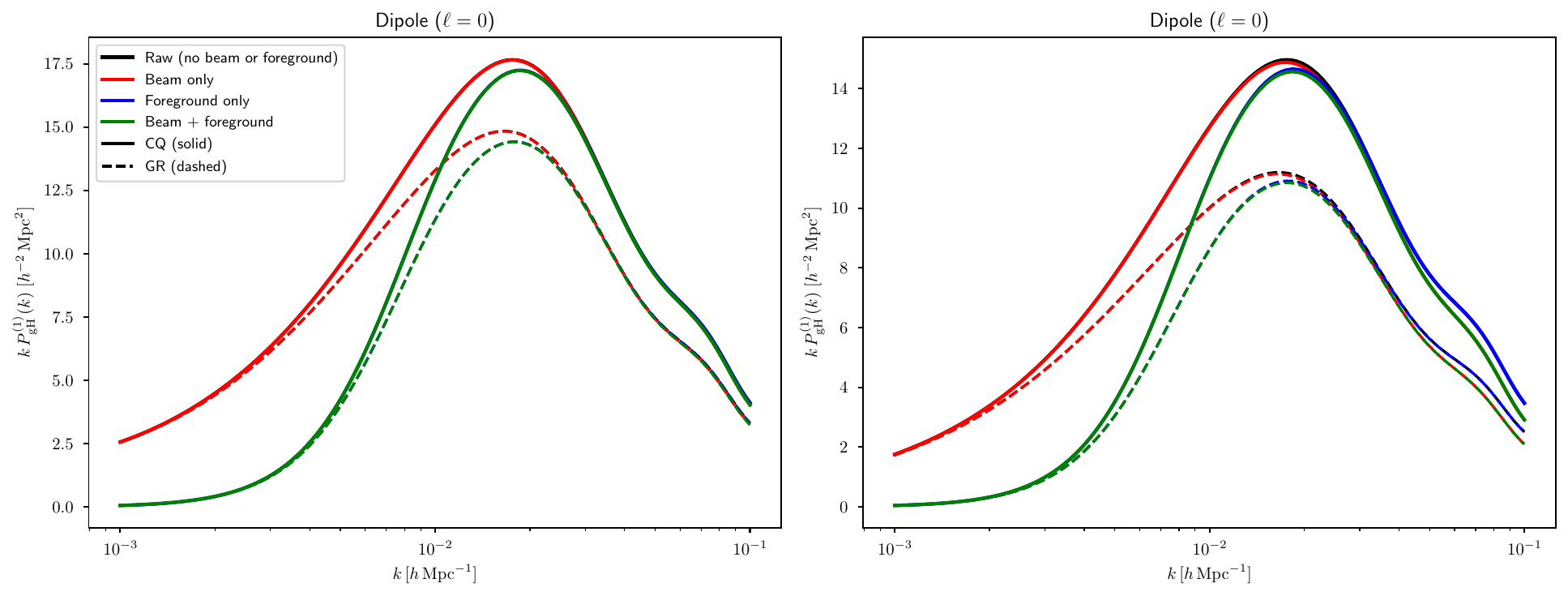}
\caption{Same as Figure \ref{fig:observed_even_power} for odd multipole ($\ell=1$).}
\label{fig4:frac MG odd multipole power}
\end{figure}

Figure~\ref{fig:observed_even_power} compares the observed even multipoles of the galaxy--HI cross power spectrum in coupled quintessence (CQ) and GR for the DESI BGS $\times$ SKAO Band~2 and DESI ELG $\times$ SKAO Band~1. The predictions are shown both before and after accounting for the instrumental beam and foreground effects while the corresponding odd-multipole differences, including the relativistic dipole, are shown in Fig.~\ref{fig4:frac MG odd multipole power}.
Since the foreground cut and beam response modify the angular weighting of the cross-power spectrum, their impact can differ between multipoles. We quantify the resulting changes in the signal-to-noise ratio in the following section.

\section{Signal-to-Noise and Model Detectability}\label{discussion}

Having specified the observable and its windows, we forecast the significance of the CQ--GR difference. Cross-correlating galaxies and HI exploits their different tracer responses to the same underlying fluctuations; here the immediate test is CQ against GR model. The data vector contains the galaxy auto-spectrum, the galaxy--HI cross-spectrum and the HI auto-spectrum:
\begin{equation}
\mathbf{P}
=
\left[
P_{\rm g},
P_{\rm gH},
P_{\rm H}
\right].
\label{eq:Original_DVector}
\end{equation}

For Gaussian modes we use the covariance
\citep{Montano:2026qmu}
\begin{equation}
\mathrm{Cov}(\mathbf{P},\mathbf{P})
=
\frac{k_f^{3}}
{2\pi k^{2}\Delta k\,\Delta\mu}
\begin{pmatrix}
\hat{P}_{\rm H}^{2}
&
\hat{P}_{\rm H}\hat{P}_{\rm gH}
&
\hat{P}_{\rm gH}^{2}
\\
\hat{P}_{\rm H}\hat{P}_{\rm gH}^{*}
&
\tfrac{1}{2}
\left(
\hat{P}_{\rm H}\hat{P}_{\rm g}
+
|\hat{P}_{\rm gH}|^{2}
\right)
&
\hat{P}_{\rm Hg}\hat{P}_{\rm g}
\\
\hat{P}_{\rm g}\hat{P}_{\rm gH}^{*}
&
\hat{P}_{\rm g}\hat{P}_{\rm gH}^{*}
&
\hat{P}_{\rm g}^{2}
\end{pmatrix}.
\label{eq:general_metrix}
\end{equation}

Here $k_f=2\pi/V^{1/3}$ is the fundamental wavenumber of the survey volume. We adopt $\Delta z=0.1$, $\Delta k=k_f$ and $\Delta\mu=0.04$ \citep{Kopana:2023uew,Dube:2025hqf}.

The galaxy-HI cross-power spectrum contains an imaginary component associated with the relativistic dipole, we retain its complex nature and construct a Hermitian covariance matrix, satisfying $C=C^\dagger$ \citep{Rossiter:2024tvi, Montano:2026qmu,Karagiannis:2019jjx}. Thus, the elements below the diagonal are the complex conjugates of the corresponding upper triangular elements, $C_{ji}=C_{ij}^{*}$ in \eqref{eq:general_metrix}.

Instrumental noise in the HI intensity-mapping survey and galaxy shot noise in the DESI samples contribute  enter the observed auto-spectra:

\begin{equation}
    \hat{P}_{\rm H}(z,k,\mu)
    =
    E^{2}_{\rm H}(z,k,\mu)P_{\rm H}(z,k,\mu)
    + P_{\rm noise}(z), \quad    \hat{P}_{\rm g}(z,k,\mu)
    =
    P_{\rm g}(z,k,\mu)
    +\frac{1}{\bar{n}_{\rm g}(z)}\;,
\end{equation}

where $P_{\rm noise}(z)$ denotes the HI instrumental noise power spectrum \citep{Jolicoeur:2020eup,Bull:2014rha,Alonso:2017dgh,Jolicoeur:2023tcu,
Kopana:2023uew,Kopana:2024ndr,Villaescusa-Navarro:2018vsg,Santos:2015hra,
Castorina:2016bfm,CosmicVisions21cm:2018rfq} and $\bar{n}_{\rm g}(z)$ is the comoving number density of the galaxy tracer, given for DESI BGS by \citep{DESI:2016fyo,Jolicoeur:2023tcu,Hahn:2022dnf,Gonzalez:2026gjd}
\begin{equation}
\begin{aligned}
P_{\rm noise}(z)
&= \frac{\Omega_{\mathrm{sky}}}{2t_{\mathrm{tot}}}
\frac{\lambda_{21}(1+z)\chi^2(z)}{\mathcal{H}(z)}
\left[\frac{T_{\rm sys}(z)}{\bar{T}_{\rm H}(z)}\right]^2
\frac{1}{N_{\rm d}},\\
\bar{n}_g(z)
&= 0.465z^{0.421}\exp{\left(-15.8z\right)} - 0.000138
\quad h^{3}\mathrm{Mpc}^{-3}\;,
\end{aligned}
\label{eq:noise_models}
\end{equation}
while the corresponding DESI ELG values are listed in Table~\ref{tab:desi_elg_number_density}, following \citep{Dlamini:2023afk,Jelic-Cizmek:2020pkh,Legrand:2020sek}.

\begin{table}[htbp]
    \centering
    \caption{Redshift-dependent galaxy number density adopted for the DESI ELG tracer \citep{Jelic-Cizmek:2020pkh}.}
    \label{tab:desi_elg_number_density}
    \begin{tabular}{cc|cc}
    \hline
    $z$ & $\bar{n}_g(z)\,[h^3\,\mathrm{Mpc}^{-3}]$
    & $z$ & $\bar{n}_g(z)\,[h^3\,\mathrm{Mpc}^{-3}]$ \\
    \hline
    0.60 & $2.80\times10^{-4}$ & 1.15 & $4.50\times10^{-4}$ \\
    0.65 & $5.60\times10^{-4}$ & 1.20 & $4.20\times10^{-4}$ \\
    0.70 & $1.00\times10^{-3}$ & 1.25 & $3.90\times10^{-4}$ \\
    0.75 & $1.35\times10^{-3}$ & 1.30 & $2.20\times10^{-4}$ \\
    0.80 & $1.05\times10^{-3}$ & 1.35 & $1.40\times10^{-4}$ \\
    0.85 & $9.00\times10^{-4}$  & 1.40 & $1.30\times10^{-4}$ \\
    0.90 & $8.00\times10^{-4}$  & 1.45 & $1.15\times10^{-4}$ \\
    0.95 & $7.20\times10^{-4}$  & 1.50 & $1.00\times10^{-4}$ \\
    1.00 & $6.20\times10^{-4}$  & 1.55 & $8.00\times10^{-5}$ \\
    1.05 & $5.30\times10^{-4}$  & 1.60 & $6.50\times10^{-5}$ \\
    1.10 & $4.80\times10^{-4}$  &      & \\
    \hline
    \end{tabular}
\end{table}

The adopted SKAO specifications are summarized in Table~\ref{tab:skao-band2_specs}\;. The system temperature from \citep{PUMA:2019jwd,Berti:2021ccw,Furlanetto:2006jb}

\begin{align}
    T_{\rm{sys}}(z) &=  T_{\rm{d}} + T_{\rm{sky}}(z) = 25.0 + \left[
2.7 + 25
\left(
\frac{400\,\mathrm{MHz}}{\nu_{21}/(1+z)}
\right)^{2.75}
\right]\,\mathrm{K}\;, 
    \label{eq:Tsys}
\end{align}

Where $\nu_{21} = 1420 \; \rm{MHz}$.

The signal vector for each multipole is the difference between CQ and GR predictions:
\begin{equation}
\mathbf{D}_{\ell}
=
\Big[
\Delta \mathbf{P}^{(\ell)}\Big]\;,
\label{eq:data_vector}
\end{equation}
where
\begin{equation}
\Delta \mathbf{P}^{(\ell)}
=
\mathbf{P}^{(\ell)}_{\rm MG}-\mathbf{P}^{(\ell)}_{\rm GR}.
\end{equation}
Here the subscript MG denotes the CQ fifth-force prediction. Projecting the covariance onto Legendre polynomials
\begin{equation}
C_{(\ell,\ell')}(z,k)
=
\frac{(2\ell +1)(2\ell' +1)}{2}
\int_{-1}^{1}
d\mu\;
\mathcal{L}_{\ell}(\mu)\;
\mathcal{L}_{\ell'}(\mu)
\,
\mathrm{Cov}[\;\mathbf{P}^{(\ell)}_{\rm{GR}},\mathbf{P^{(\ell)}_{\rm{GR}}}\; ],
\end{equation}
where $\mathcal{L}_{\ell}$ are given in \eqref{eq:legendre_polynomials} and in \eqref{eq:general_metrix} the $\mathbf{P}=\mathbf{P}_{\rm{GR}}$.

We evaluate the covariance at the GR reference model, so the SNR measures the CQ--GR difference relative to the uncertainty expected under GR. Evaluating each multipole separately identifies the angular modes most sensitive to the fifth-force signal. 

For a redshift bin centred at $z$, the SNR is defined as

\begin{align}
\mathrm{SNR}_{\ell}(z)^2
=\sum_{z}
\sum_{i,j} \mathbf{D}_{\ell} (z,k_{i})\;\bigg{[}C_{\ell,ij}^{-1}(z)\bigg{]}\;\mathbf{D}_{\ell}(z,k_{j})\;, 
\quad
C_{\ell,ij}(z)
&=
\begin{cases}
C_{\ell,ii}(z), & i=j,\\
0, & i\neq j,
\end{cases}
\label{eq:gr_snr}
\end{align}
We adopt a Gaussian covariance approximation for each power-spectrum multipole $(\ell =
\ell')$, following the formalism of \citep{Berti:2023viz,Grieb:2015bia}.
The cumulative SNR up to redshift $z$ is then obtained by summing the
information from all preceding redshift bins,
\begin{equation}
\rm{SNR}_{\ell}(\leq z)^{2}
=
\sum_{z'} \rm{SNR}_{\ell}(z')^2
.
\label{eq:cumulative_SNR}
\end{equation}

\begin{figure}[! h]
\centering 
\includegraphics[width=15.6cm, height=10cm]{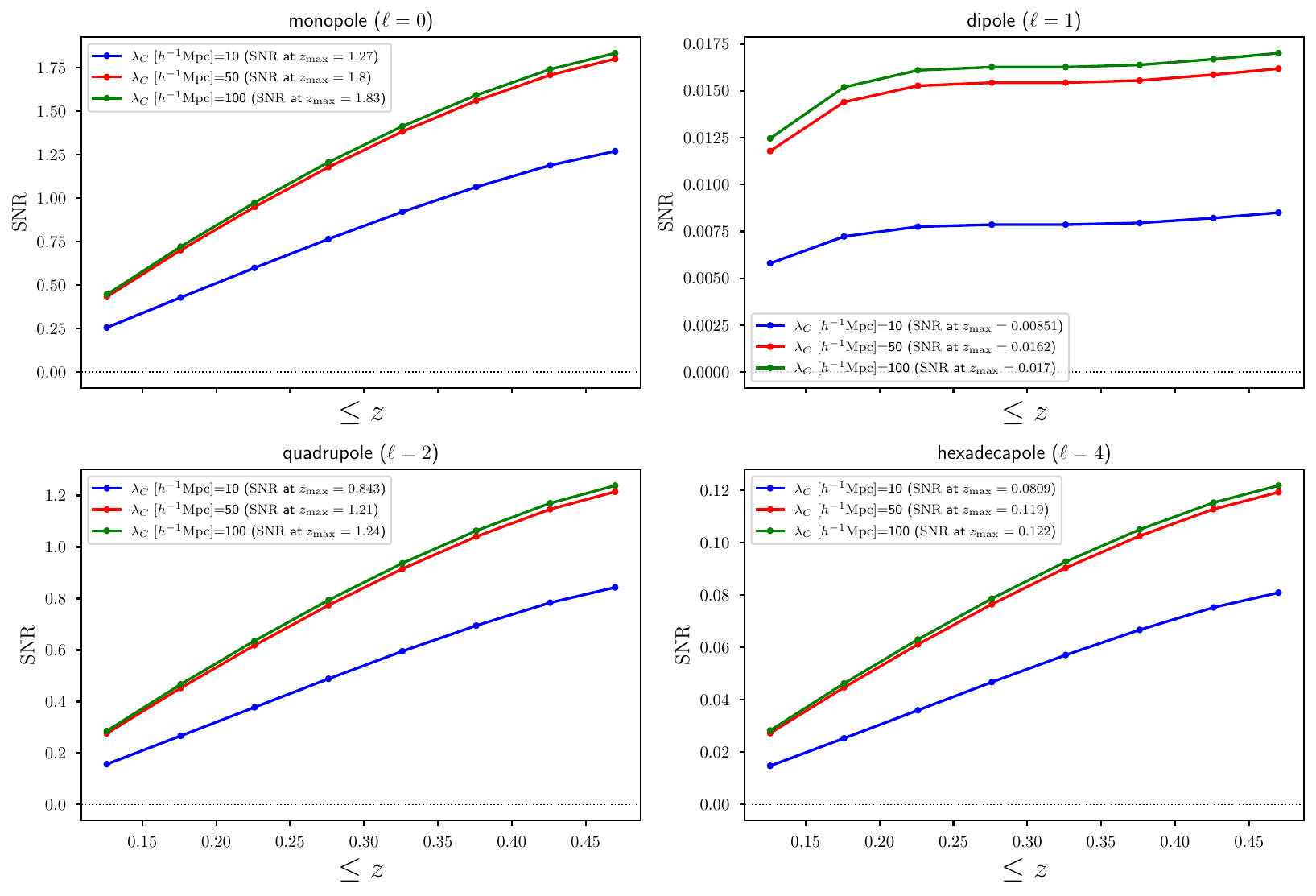}
\caption{Predicted cumulative MG$-$GR signal-to-noise ratio as a function of the maximum redshift $z$ for the DESI BGS $\times$ SKAO Band 2 combination, including the monopole, dipole, quadrupole, and hexadecapole. The fiducial amplitude of the CDM scalar coupling strength parameter is fixed at $\beta^\star = 1.0$, with a transition redshift of $z_\star = 1$.}
\label{fig:DESI_SKABand2_relativistic_effects}
\end{figure}

\begin{figure}[! h]
\centering 
\includegraphics[width=15.6cm, height=10cm]{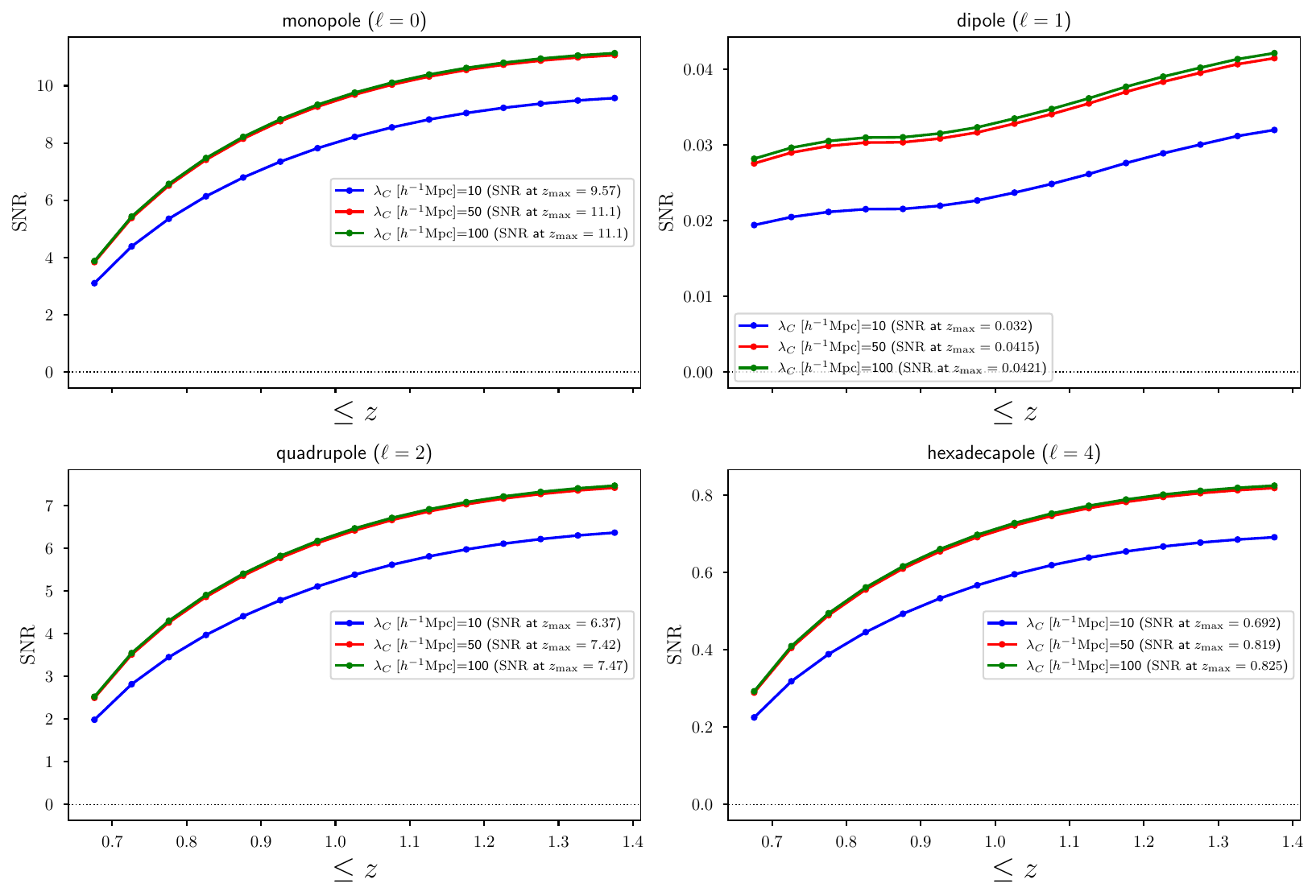}
\caption{Same as Figure \ref{fig:DESI_SKABand2_relativistic_effects} but for the DESI ELG $\times$ SKAO Band 1 combination with a transition redshift of $z_\star = 2$.}
\label{fig:DESIELG_SKABand1_relativistic_effects}
\end{figure}

Figures~\ref{fig:DESI_SKABand2_relativistic_effects} and \ref{fig:DESIELG_SKABand1_relativistic_effects} show the cumulative SNR as a function of the maximum included redshift for DESI BGS $\times$ SKAO Band~2 and DESI ELG $\times$ SKAO Band~1, respectively. In both configurations, the even multipoles dominate: the monopole contributes most strongly, followed by the quadrupole and hexadecapole. This is expected because the leading Kaiser density--velocity contribution generates even multipoles \citep{Kaiser:1987qv,Bonvin:2011bg,Hall:2012wd}, whereas local relativistic odd terms are suppressed on sub-horizon scales by a factor of order $\mathcal H/k$.

The final cumulative SNRs show that changing the Compton wavelength across the range considered has only a small effect in either survey. We also examined the impact of beam and foreground effects on the DESI BGS $\times$ SKAO Band~2 forecasts, finding that their inclusion leads to only modest changes across all multipoles. The dipole remains particularly weak in this configuration, and including the observational windows does not materially alter that conclusion.

For the higher-redshift DESI ELG $\times$ SKAO Band~1, which uses $z_\star=2$, varying the Compton wavelength again produces only small changes in the cumulative SNRs. The beam and foreground windows have little effect on the monopole and a modest effect on the quadrupole, while they increase the dipole and hexadecapole more noticeably. Even with this increase, the dipole remains subdominant to the even multipoles.


Although the ELG survey extends to higher redshift and uses an earlier transition redshift, its SNR cannot be compared with the BGS result as a test of $z_\star$ alone: the tracer populations and instrumental specifications also differ. The comparison indicates that extending the redshift reach does not by itself make the odd-parity signal dominant. More generally, the dipole sensitivity depends on the relative tracer biases, relativistic selection responses, and cross-spectrum covariance. Other tracer combinations may yield stronger dipole constraints, but that possibility is not demonstrated by the two configurations considered here.

\section{Conclusion}\label{conclusion}

We have forecast the difference between coupled quintessence (CQ) and GR in the DESI-like galaxy $\times$ SKAO-like HI cross-power spectrum, emphasizing the relativistic dipole. Different tracers respond differently to the same matter fluctuations, so their odd cross-correlation can carry information complementary to conventional even multipoles \citep{Castello:2024jmq}.

Previous studies show that dipole detectability is strongly dependent on tracer bias contrast \citep{Bonvin:2023jjq,Bonvin:2022tii,Castello:2024jmq}. Here we have addressed the prerequisite question of whether this particular CQ--GR difference is detectable in the chosen cross-spectrum.

For the adopted CDM-coupled model, the even multipoles dominate the CQ--GR SNR. The dipole remains below unity in the tabulated survey configurations, despite its distinct odd-parity response. This conclusion applies to the assumed tracer populations, redshift ranges, covariance and modelling choices; it does not establish a general limit on dipole measurements.

The tracer-dependent odd signal can remain small when the effective bias and selection responses offer little contrast. Cross-correlating two tracers therefore does not, by itself, guarantee a high dipole SNR.

We also examined the impact of the observational windows and found that the weak dipole in these forecasts cannot be explained solely by their effects.

Another extension is to test physically motivated scale dependence in galaxy and HI bias, especially toward quasi-linear scales \citep{Wang:2019rub,Penin:2017xyf,Sarkar:2015dib,Cresswell:2008aa}. The galaxy-bias prescription \eqref{eq:desi_galaxy_bias} already inherits scale dependence through the CQ growth factor, while the HI fit \eqref{eq:bias_HI} depends only on redshift, additional bias-scale dependence could affect the multipoles and their covariance. Future analyses should propagate survey-calibrated bias models through the cross-spectrum, multipole covariance and cumulative SNR rather than assume that a scale-dependent bias necessarily enhances the dipole. Together with a direct GBD--CQ comparison, this will clarify which tracer configurations can use odd multipoles to distinguish gravitational physics from dark-sector interactions. \citep{Desjacques:2016bnm,2011PhRvD..83f3511P,Stucker:2024pjf,Paranjape:2025jyt}\;.

Furthermore, recent work by \citep{Montano:2024xrr} has highlighted the potential of multi-tracer approaches for recovering cosmological information from large-scale structure at low redshifts. In particular, they demonstrate the benefits of separating a galaxy population into bright and faint samples to improve the extraction of large-scale relativistic signals. Similarly, \citep{Castello:2024lhl} investigate the benefits of multi-tracing bright and faint galaxy populations in a model-independent test of the equivalence principle. Their forecasts show that, although relativistic corrections can be detected with high significance using DESI, substantially more ambitious survey specifications, such as those of SKA2, are required to obtain competitive constraints on the equivalence-principle test parameter. These studies motivate investigating whether a complementary multi-tracer approach, based on cross-correlating different types of tracers rather than subdividing a single galaxy population, can provide additional information on large scales. In this context, the DESI Bright Galaxy Survey (BGS), owing to its low-redshift coverage, provides a promising galaxy sample for cross-correlations with HI intensity mapping. Such a combination offers an opportunity to explore whether the complementary clustering information carried by optical galaxies and neutral hydrogen can improve the recovery of relativistic signatures. This motivates further studies of DESI BGS-HI cross-correlations to assess their potential for extracting relativistic information on large scales.

Given the relatively low detection significance of the relativistic dipole in our forecasts, future work should investigate additional contributions that may affect its detectability. In particular, we aim to include integrated relativistic effects and wide-separation corrections. Their impact on the cross-power-spectrum multipoles and covariance will help establish whether a more complete modeling of relativistic effects and tracer bias can improve the sensitivity to departures from GR.

\bigskip \bigskip \bigskip 
\noindent
\textbf{Acknowledgments} \\\\
We would like to thank the Cosmology Group at the UNISA Centre for Astrophysics and Space Science for their valuable discussions and support. We are particularly grateful to Sheean Jolicoeur and Sêcloka L. Guedezounme from the University of the Western Cape for their helpful discussions and contributions. Mponeng Kopana acknowledges financial support from the National Research Foundation (NRF) through a Postdoctoral Fellowship.


\appendix

\section{Perturbative solution for the modified growth factor}\label{Append}

For completeness, we summarize the perturbative growth construction used to relate the effective coupling to the observable growth factor. In linear theory, changes to the effective coupling alter the evolution of matter perturbations \citep{Tsujikawa:2007gd,Tsujikawa:2007tg}:

\begin{equation}
\ddot{\delta}_m
+
2H\dot{\delta}_m
-
\frac{3}{2}H^2\Omega_m(z)
\mathcal{G}(z,k)\delta_m
=
0.
\label{eq:matter_growth}
\end{equation}
Equivalently, the logarithmic growth rate can be defined using the matter contrast:
\begin{equation}
f(z,k)
\equiv
-\frac{d\ln \delta_{m}}
{d\ln(1+z)},
\end{equation} 
Using $\delta_m\propto D$, we write it in terms of the growth factor:

\begin{equation}
f(z,k)
\equiv
-\frac{d\ln D(z,k)}
{d\ln(1+z)},
\label{eq:appendix_growthrate}
\end{equation}
The GR and CQ growth rates then read

\begin{equation}
f_{\rm GR}(z)
=
-\frac{d\ln D_{\rm GR}(z)}
{d\ln(1+z)},
\qquad
f_{\rm MG}(z,k)
=
-\frac{d\ln D_{\rm MG}(z,k)}
{d\ln(1+z)}.
\end{equation}

Following \citep{Castello:2024jmq}, the modified growth factor is written as a perturbation around the General Relativity solution,

\begin{equation}
D_{\rm MG}(z,k)
=
D_{\rm GR}(z)
\left[
1+\epsilon(z,k)
\right],
\label{eq:appendix_DMG}
\end{equation}

where the perturbation satisfies
$|\epsilon|\ll1$.

Substituting \eqref{eq:appendix_DMG} into the definition of the growth rate gives

\begin{equation}
f_{\rm MG}
=
f_{\rm GR}
+
\frac{1}{1+\epsilon}
\frac{d\epsilon}
{d\ln(1+z)}.
\label{eq:appendix_fMG_exact}
\end{equation}

Expanding for $|\epsilon|\ll1$ and neglecting terms of order
$\mathcal{O}(\epsilon^2)$ yields

\begin{equation}
f_{\rm MG}
\simeq
f_{\rm GR}
+
\frac{d\epsilon}
{d\ln(1+z)}.
\label{eq:appendix_fMG_linear}
\end{equation}

The growth-rate equation corresponding to \eqref{eq:matter_growth} is

\begin{equation}
\frac{df}{d\ln(1+z)}
-
f^2
-
\left(
1+\frac{\dot H}{H^2}
\right)f
=
-\frac{3}{2}
\Omega_m(z)
\mathcal{G}(z,k),
\label{eq:appendix_growth_eq}
\end{equation}

where $\mathcal{G}(z,k)$ denotes the effective gravitational coupling. In General Relativity \citep{Samanta:2026pvb},

\begin{equation}
\mathcal{G}=1,
\qquad
f_{\rm GR}\simeq
\Omega_m^\gamma,
\end{equation}

with $\gamma=0.55$ the growth index \citep{Deliduman:2025edq}. The linear-order growth-rate difference is

\begin{equation}
\Delta f
\equiv
f_{\rm MG}-f_{\rm GR} =\frac{d\epsilon}
{d\ln(1+z)},
\end{equation}

Substitution into \eqref{eq:appendix_growth_eq}, neglecting $(\Delta f)^2$, gives

\begin{equation}
\frac{3}{2}
\Omega_m
\left(
\mathcal{G}-1
\right)
=
\frac{d(\Delta f)}
{d\ln(1+z)}
-
\left[
2f_{\rm GR}
+
1
+
\frac{\dot H}{H^2}
\right]
\Delta f\;.
\end{equation}

Thus the growth perturbation obeys

\begin{equation}
\frac{d^2\epsilon}
{d[\ln(1+z)]^2}
-
\left[
2f_{\rm GR}
+
1
+
\frac{\dot H}{H^2}
\right]
\frac{d\epsilon}
{d\ln(1+z)}
=
\frac{3}{2}
\Omega_m
\left(
\mathcal{G}-1
\right).
\label{eq:appendix_eps}
\end{equation}

Introducing an auxiliary variable reduces this to a first-order equation:

\begin{equation}
u(z)
=
\frac{d\epsilon}
{d\ln(1+z)}, \quad \rightarrow \quad \frac{du}{d\ln(1+z)}
-
P(z)u
=
S(z),
\end{equation}
Here the coefficient and source are

\begin{equation}
P(z)
=
2f_{\rm GR}
+
1
+
\frac{\dot H}{H^2}, \quad \text{and} \quad S(z)
=
\frac{3}{2}
\Omega_m(z)
\left[
\mathcal{G}(z,k)-1
\right].
\end{equation}

The source $S(z)$ drives the departure from GR. The integrating-factor expression for the growth-rate perturbation is

\begin{equation}
\frac{d\epsilon}
{d\ln(1+z)}
=
\frac{1}
{D_{\rm GR}^{2}(z)\,H(z)/(1+z)}
\int
\frac{3}{2}
\Omega_m(\tilde z)
\left[
\mathcal{G}(\tilde z,k)-1
\right]
D_{\rm GR}^{2}(\tilde z)
\frac{H(\tilde z)}
{1+\tilde z}
\,d\ln(1+\tilde z),
\label{eq:appendix_epsprime}
\end{equation}

and the perturbation to the growth factor follows from

\begin{equation}
\epsilon(z)
=
\int
\frac{d\epsilon}
{d\ln(1+\tilde z)}
\,d\ln(1+\tilde z).
\label{eq:appendix_epssolution}
\end{equation}

Equations~\eqref{eq:appendix_epsprime} and \eqref{eq:appendix_epssolution} express the connection between the effective growth coupling, growth rate and growth factor.
\bibliographystyle{JHEP}
\bibliography{reference_library}

\end{document}